\documentclass{aa}  

\usepackage{graphicx, xcolor}
\usepackage[utf8]{inputenc}
\usepackage{newunicodechar}
\newunicodechar{⁻}{\textsuperscript{-}}
\usepackage{txfonts}
\usepackage{caption}
\usepackage{textcomp}
\usepackage{orcidlink}
\usepackage{natbib}
\usepackage{booktabs}
\usepackage{amsmath}
\usepackage{setspace}
\usepackage{hyperref}
\usepackage{subcaption}

\usepackage{physics}
\usepackage{ulem}
\hypersetup{
    colorlinks=true,
    citecolor=black,
    linkcolor=blue,
    filecolor=blue,      
    urlcolor=blue
    }
\begin{document}

   \title{White dwarf pollution in open clusters:\\Comet injection driven by cluster tides in the Hyades}

   \titlerunning{White dwarf pollution in open clusters}

%
%
%

   \author{X. P\'erez-Couto\inst{1, 2}\corrauth{xabier.perez.couto@udc.gal}        
        \and E. Villaver\inst{3, 4}\email{eva.villaver@iac.es}
        \and N. F. Zabihi\inst{5, 6}\email{nooshineh.zabihi@icc.ub.edu}
        \and A. J. Mustill\inst{7}\email{alexander.mustill@fysik.lu.se}
        \and S. Torres\inst{3,4}\email{santiago.torres@iac.es}
        \and M. Manteiga\inst{8,2}\email{minia.manteiga@udc.es}
        \and J.~L.~Gragera-M\'as\inst{9,10}\email{jlgragera@cab.inta-csic.es}}

   \institute{Universidade da Coruña (UDC), Department of Computer Science and Information Technologies, Campus de Elviña s/n, 15071 A Coruña, Galiza, Spain
   \and CIGUS CITIC, Centre for Information and Communications Technologies Research, Universidade da Coruña, Campus de Elviña s/n, 15071 A Coruña, Galiza, Spain
   \and Instituto de Astrofísica de Canarias, 38200 La Laguna, Tenerife, Spain
   \and Universidad de La Laguna (ULL), Astrophysics Department, 38206 La Laguna, Tenerife, Spain
   \and Department of Physics, Institute for Advanced Studies in Basic Sciences (IASBS), 444. Prof. Sobouti Blvd., Zanjan 45137-66731, Iran
   \and Institut de Ciències del Cosmos (ICCUB), Universitat de Barcelona (UB), Martí i Franquès 1, 08028 Barcelona, Spain
   \and Lund Observatory, Division of Astrophysics, Department of Physics, Lund University, Box 118, 22100, Lund, Sweden
   \and Universidade da Coruña (UDC), Department of Nautical Sciences and Marine Engineering, Paseo de Ronda 51, 15011 A Coruña, Galiza, Spain
   \and Centro de Astrobiolog\'ia (CAB), CSIC-INTA, Camino Bajo del Castillo s/n, 28692 Villanueva de la Ca\~nada, Madrid, Spain
   \and Departamento de F\'{i}sica de la Tierra y Astrof\'{i}sica, Facultad de Ciencias F\'{i}sicas, Universidad Complutense de Madrid, 28040 Madrid, Spain}

   \date{Received 13 September 2026 / Accepted 29 December 2026}

 
\abstract
{Between a quarter and a half of white dwarfs (WDs) are polluted by metals, yet the mechanisms that deliver this material remain debated. External channels, such as Galactic tides and stellar flybys, have so far been evaluated only for field stars, neglecting the denser, kinematically colder open clusters in which many WDs were born. The Hyades hosts seven WDs within its tidal radius, four of them polluted.}
{We investigate whether cluster tides, or the higher rate of stellar flybys, can trigger comet injection consistent with the observed pollution of the Hyades WDs.}
{We develop an analytic model of the tidal field of an open cluster and show that it reduces to the Galactic-tide formalism with the local density replaced by an effective density, $\rho_{\rm eff}=[\bar{\rho}_{\rm enc}(R)-\rho(R)]/2$, which peaks near the cluster centre. We apply it to seven single Hyades WDs with \textit{Gaia} astrometry and ESPRESSO/HIRES radial velocities, and quantify the effect of each close stellar encounter using Monte Carlo linear orbit propagation.}
{Adopting a Sun-like exo-Oort cloud, conservatively depleted by cluster stripping and asymptotic giant branch (AGB) mass loss, we predict accretion rates of $\sim10^{6}$\,g\,s$^{-1}$. Our instantaneous rates agree to within 1\,dex with those inferred from UV silicon abundances for the three known DAZs, and lie at or below the upper limits for the two unpolluted WDs. We identify 3--8 recent loss-cone-filling encounters per WD. In our impulsive approximation, their contribution is typically an order of magnitude smaller than that of the cluster tide, although still above the UV detection threshold for most WDs.}
{Cluster tides can provide an efficient channel for WD pollution in open clusters. Our framework offers a simple way to estimate cluster-tide-driven accretion rates and to select the most promising targets for UV spectroscopic searches for metal pollution.}


   \maketitle
   \nolinenumbers

\section{Introduction}

Between a quarter and a half of white dwarfs (WDs) show photospheric metal lines in their spectra \citep{Zuckerman2003, Koester2014}, now widely accepted to be externally supplied. Stellar evolution, the large increase in stellar radius as a giant, high mass loss, and tidal forces should prevent the survival of primordial planetary material up to a few astronomical units from the WD surface \citep[e.g.][]{Villaver2009, Kunitomo2011, Mustill2012, Nordhaus2013}. Material therefore needs to be delivered close to the WD.

Several mechanisms have been proposed over the years. Some are internally driven, including planet--planet scattering \citep{Debes2002, Mustill2018, Maldonado2020,Maldonado2021, Maldonado2022}, and secular resonances \citep{Smallwood2018}, both of which can be triggered by the stellar mass loss during its asymptotic giant branch (AGB) phase. Conversely, Galactic tides and stellar flybys have been proposed as external perturbers capable of triggering the injection of exo-Oort cloud comets into the WD's Roche radius \citep{Veras2014, Stone2015, Caiazzo2017, OConnor2023, Pham2024}. In the following, we use the terms exo-Oort cloud comet and asteroid interchangeably, without making assumptions about their composition.

Overall, it has been shown that Galactic tides can inject comets more efficiently than cumulative weak stellar flybys \citep{Heisler1986,Torres2019}. Indeed, \citet{Pham2024} reproduced detectable accretion rates through Galactic tides alone, arguing that the dynamical barrier provided by surviving planets may prevent pollution in some WDs. Rare, strong stellar flybys penetrating the inner Oort cloud can nevertheless trigger comet showers \citep{Hills1981, Heisler1987}. {The pioneering work of \citet{Heisler1990} showed that comet showers can increase injection rates by orders of magnitude,} although the probability of observing such an event around any individual WD is estimated to be $\lesssim1\%$ \citep{OConnor2023}.

Notwithstanding that, all previous studies assumed Solar-neighbourhood stellar densities and thin-disc kinematics. In the denser, kinematically colder stellar environment of open clusters, stellar flybys are expected to be more frequent and stronger, while the cluster tidal field may exceed the Galactic tide. Thus, the potential role of cluster tides in driving WD pollution remains unexplored, meriting a tailored study. 

In this paper, we test the effects of external perturbers on WD pollution using an almost ideal test case scenario: the Hyades cluster, which contains seven WDs, four of them polluted, and is close enough to have a good census of the cluster members and good 3D kinematics for these stars. To do so, we developed an analytical model showing that, within the cluster core, the cluster tidal field can dominate over the Galactic tide and significantly enhance comet injection. The paper is organised as follows: Sect.~\ref{sec:sample} describes the observational data used to test the model; Sect.~\ref{sec:dynamics} the analytic model of cluster tides and its application to the Hyades; Sect.~\ref{sec:results} the effect of stellar flybys; and in Sect.~\ref{sec:discussion} we discuss our results regarding the chemical consequences and a testable prediction. In Sect.~\ref{sec:conclusions} we summarise our conclusions.

\section{Data}\label{sec:sample}

\subsection{The Hyades cluster}\label{subsec:field_sample}

{The Hyades is the nearest open cluster to the Sun, at only $\sim 47$~pc \citep{Perryman1998, Lodieu2019}. Owing to its proximity, it has been a benchmark for stellar and Galactic astrophysics for decades, from the classical studies of its moving group \citep[e.g.][]{Eggen1958} to the \textit{Hipparcos} determination of its distance, structure, and dynamics \citep{Perryman1998}. The reddening towards the cluster is negligible \citep[$\leq 1$~mmag;][]{Taylor2006}, and its age is constrained by lithium depletion to $650\pm70$~Myr \citep{Martin2018}.}

More recently, \textit{Gaia} \citep{Gaia2023} has provided exquisite astrometric and kinematic data for the cluster, enabling an increasingly complete census of its members.  First, \cite{Lodieu2019} catalogued 381 stars within the cluster tidal radius of $\sim 10$~\,pc \citep{Perryman1998, Lodieu2019}, and 710 when including the halo out to $30$~\,pc. \cite{Evans2022} identified 979 members, including those in the tidal tails, by applying the kinematic model developed by \cite{Evans2020} to \textit{Gaia} DR2 data. They derived a total mass of $313$~M$_{\odot}$, a half-mass radius of $5.75$~pc and fitted the mass-segregated structure of the Hyades with a two-component \citet{Plummer1911} profile.

{Building on this work and on the \textit{Gaia} Catalogue of Nearby Stars \citep[GCNS,][]{Smart2021}, Zabihi et al. (in prep.) updated the observational sample using \textit{Gaia} DR3 and reassessed the membership probabilities with the \texttt{kinesis} code developed by \cite{Evans2020}. They refined the membership selection within 10 pc of the cluster centre using the spectroscopic membership information from \cite{Torres2026b}. Following the methodology of \cite{Malhotra2026}, they estimated the masses of single main-sequence and giant stars and both components of unresolved stellar binaries. Zabihi et al. (in prep.) then recalculated the radial density profiles of the Hyades using the generalised double power-law ($\alpha\beta\gamma$) model of \cite{Zhao1996}, following the parametrization of \cite{Chang_2021}. To minimise the effects of incompleteness, they selected stellar components with masses greater than $0.25\, M_\odot$, resulting in a sample of 394 stellar systems. They fitted the density profile using an unbinned, mass-weighted likelihood with the density normalised over the fitted radial range, fixing $\alpha=2$ to reduce parameter degeneracies. From the posterior distribution obtained through Markov Chain Monte Carlo (MCMC) sampling, they derived a three-dimensional half-mass radius of $4.12\pm0.17$~pc. Accounting for unresolved companions, they estimated a total stellar mass of $369\pm5\,(\mathrm{stat.})\pm15\,(\mathrm{syst.})\, M_{\odot}$ within 10 pc of the cluster centre.

Furthermore, to account for field stars that may pass close to a WD despite not being Hyades members, we searched the \textit{Gaia} catalogue for stars within 50~pc of the cluster centre. We then supplemented the available \textit{Gaia} RVs \citep{Katz2023} with measurements from APOGEE DR17 \citep{Abdurrouf2022}, GALAH DR4 \citep{Buder2025}, LAMOST DR11 \citep{Luo2026}, RAVE DR6 \citep{Steinmetz2020}, and DESI DR1 \citep{Koposov_2026}. When a star has two or more RVs measurements, we adopted the one with the smallest uncertainty. Sources with RV uncertainties larger than $5$~km s$^{-1}$ were removed. In addition, we applied a zero-point correction following Gragera-M\'as et al. (in prep.) to place all the RVs measurements on the \textit{Gaia} reference frame. This resulted in a sample of $15\,016$ stars with full 6D kinematic information, 328 of which are confirmed Hyades members.

\subsection{Hyades WDs}\label{subsec:hyadeswds}

 The Hyades cluster hosts nine known single WDs, two of which are likely escaping. Eight were classified by \citet{Pasquini2023}, including the two polluted DAs, LAWD 18 and HZ 7, identified by \citet{Farihi2013}; and the DBAZ, LP 475-242,  from \citet{Zuckerman2013}. Their radial velocities (RV$_{\rm obs}$) were measured by \citet{Pasquini2023} and \citet{Zuckerman2013} using the ESPRESSO \citep[$R\sim 140\,000$,][]{Pepe2021}, and the HIRES \citep[$R\sim 40\,000$,][]{Vogt1994} echelle spectrometers, respectively. We obtained the remaining astrometric parameters from \textit{Gaia}, corrected the parallaxes following the recipe of \citet{Lindegren2021}, the proper motions as in \citet{Cantat-Gaudin2021}, and inflated the parallax uncertainties according to \citet{MaizApellaniz2022}. 

Subsequently, we used the \textit{Gaia} $G_{BP},\,G_{RP},\,G$ photometry, parallax and their corresponding errors to interpolate the effective temperature ($T_{\rm eff}$), surface gravity ($\log{g}$), mass ($M_{\rm WD}$), radius ($R_{\rm WD}$), and cooling age ($\tau_{\rm cool}$) through $10\,000$ Monte Carlo (MC) realisations in the models of \citet{Bedard2020}, by means of the \texttt{WD\_models}\footnote{\url{https://github.com/SihaoCheng/WD_models}} library \citep{Cheng2024}. There is no need to correct the photometry for extinction due to the proximity of the cluster \citep{Taylor2006}. The resulting $M_{\rm WD}$ and $R_{\rm WD}$ are then used to compute the gravitational redshift $v_{\rm GR} = GM_{\rm WD}/(R_{\rm WD} c)$, with $c$ being the speed of light, to correct RV$_{\rm obs}$ and obtain the real or kinematic RV$_{\rm kin}$ of the WD. The uncertainty in the gravitational redshift is added in quadrature to that of the spectroscopic radial velocity and, in fact, dominates the total uncertainty (Table~\ref{tab:wd_sample}).

The astrometric parameters from \textit{Gaia} and their RV$_{\rm obs}$ are used to compute the Cartesian heliocentric $X$, $Y$, $Z$ positions and $U$, $V$, $W$ velocities corrected to the Local Standard of Rest (LSR). With that aim, we used the \texttt{astropy} package \citep{The_Astropy_Collaboration2022}, and adopted a Solar velocity relative to the LSR of $(U_\odot,V_\odot,W_\odot) = (11.1, 12.24, 7.25)$ km s$^{-1}$ \citep{Schonrich2010}. Subsequently, we computed the distance of each WD to the cluster centre, using the value from Zabihi et al. (in prep.): $\left(X, Y, Z\right)=(17.50\pm0.07, 40.99\pm0.08, 12.93 \pm 0.05)$~pc.

Two WDs (HZ 4 and GD 52) are located at distances of 14 and 15~pc to the cluster centre, respectively, and thus well out of the Hyades tidal radius defined as $\lesssim  10$~pc \citep[][]{Lodieu2019}. Since these objects lie in the Galactic-tide-dominated regime, whereas our focus is on the effects of the cluster tide, we exclude them from the rest of the analysis in the paper. We point out that the remaining seven single WDs match those belonging to the updated census of Hyades WDs of \citet{Jadhav2026}.

We provide in Table \ref{tab:wd_sample} the final sample of seven WDs used in our study with their atmospheric and kinematic properties. {Five of these WDs were observed with HST/COS far-UV spectroscopy \citep[programme $17\,698$, Cycle 32;][]{Gaensicke2024}.} Based on their observations, Sahu et al. (in prep.) detected $\mathrm{Si}$ on the previously known polluted objects LAWD 18 and HZ 7, as well as, for the first time, in LAWD 19. By contrast, no traces of metals were detected in EGGR 29 or in HG 7-85. HZ 14 and LP 475-242 have not yet been observed in the UV. While the polluted nature of LP 475-242 was already confirmed at optical wavelengths by \citet{Zuckerman2013}, whether HZ 14 is polluted or not cannot be assessed with the current observations.

\begin{table*}[ht]
\centering
\caption{Spectral type, atmospheric, and kinematic parameters of the seven Hyades WDs studied in this work. \label{tab:wd_sample}}
\setlength{\tabcolsep}{3.5pt}
\footnotesize
\begin{tabular}{lllccccccc}
\hline\hline
Name & \textit{Gaia} DR3 ID & SpT & $T_{\mathrm{eff}}$ & $\log g$ & $M_{\rm WD}$ & $\tau_{\rm cool}$ & RV$_{\rm obs}$ & $v_{\mathrm{GR}}$ & RV$_{\rm kin}$ \\
 & & & (K) & (dex) & ($M_{\odot}$) & (Myr) & (km\,s$^{-1}$) & (km\,s$^{-1}$) & (km\,s$^{-1}$) \\
\hline
LAWD 18   & 3313606340183243136 & DAZ \tablefootmark{a, b}  & $18800 \pm 400$ & $8.10 \pm 0.03$   & $0.679 \pm 0.016$ & $112 \pm 3$    & $75.5 \pm 0.4$\tablefootmark{d}   & $35.5 \pm 1.5$ & $40.0 \pm 1.5$ \\
LAWD 19   & 3313714023603261568 & DAZ \tablefootmark{b}  & $23300 \pm 500$ & $8.09 \pm 0.03$   & $0.685 \pm 0.016$ & $39.3 \pm 1.4$ & $74.89 \pm 0.05$\tablefootmark{d} & $35.4 \pm 1.5$ & $39.5 \pm 1.5$ \\
LP 475-242 & 3308403897837092992 & DBAZ \tablefootmark{c} & $14900 \pm 300$ & $8.22 \pm 0.03$   & $0.724 \pm 0.017$ & $307 \pm 3$    & $85.7 \pm 1.4$\tablefootmark{c}   & $42.0 \pm 1.7$ & $44 \pm 2$     \\
HZ 7      & 3306722607119077120 & DAZ \tablefootmark{a, b}  & $20400 \pm 400$ & $8.08 \pm 0.03$   & $0.670 \pm 0.016$ & $75 \pm 2$     & $76.2 \pm 0.2$\tablefootmark{d}   & $34.5 \pm 1.4$ & $41.7 \pm 1.4$ \\
EGGR 29   & 45980377978968064   & DA \tablefootmark{d}   & $15100 \pm 300$ & $8.36 \pm 0.02$   & $0.836 \pm 0.015$ & $362 \pm 8$    & $94.0 \pm 0.3$\tablefootmark{d}   & $53.1 \pm 1.9$ & $40.9 \pm 1.9$ \\
HZ 14     & 3294248609046258048 & DA \tablefootmark{d}   & $26600 \pm 500$ & $8.11 \pm 0.03$   & $0.702 \pm 0.018$ & $18.9 \pm 0.7$ & $76.2 \pm 0.5$\tablefootmark{d}   & $36.6 \pm 1.7$ & $39.6 \pm 1.8$ \\
HG 7-85   & 39305036729495936   & DA \tablefootmark{d}   & $14300 \pm 200$ & $8.345 \pm 0.017$ & $0.826 \pm 0.011$ & $410 \pm 7$    & $88.8 \pm 0.2$\tablefootmark{d}   & $52.0 \pm 1.4$ & $36.8 \pm 1.4$ \\
\hline
\end{tabular}
\tablefoot{\tablefoottext{a}{\citet{Farihi2013};}
\tablefoottext{b}{Sahu et al. (in prep.);}
\tablefoottext{c}{\citet{Zuckerman2013};}
\tablefoottext{d}{\citet{Pasquini2023}.}}
\end{table*}

\section{Cluster tides}\label{sec:dynamics}

\subsection{Analytic model}\label{sec:analytic_model}
To quantify the tidal influence of the Hyades cluster on its member stars, we first need to derive the tidal tensor associated with the cluster gravitational potential. Let $\Phi(\mathbf{\mathbf{R}})$ be the gravitational potential of the cluster at the position $\mathbf{R}$ of a star with Cartesian coordinates $\mathbf{R}=(x_1, x_2, x_3)$ with respect to the cluster's centre. Since the cluster is assumed to be spherical, then $\Phi(\mathbf{R}) = \Phi (R)$, with $R=|\mathbf{R}|$, and therefore the tidal tensor, defined as $T_{ij} = \partial^2{\Phi}/\partial{x_i}\partial{x_j}$, can be expressed as
\begin{equation}\label{eq:sphericaltensor}
    \mathbf{T} = \frac{\Phi'(R)}{R}\mathbf{I} + \left[\Phi''(R) - \frac{\Phi'(R)}{R} \right]\hat{\mathbf{n}}\hat{\mathbf{n}}^{\rm T},
\end{equation}
with $\hat{\mathbf{n}} = \mathbf{R}/{R}$ being the unit vector in the radial direction. In the following, we will denote $T_{rr} = \Phi''(R)$ and $T_{\theta\theta} = T_{\phi\phi} = \Phi'(R)/R$ as the eigenvalues of $\mathbf{T}$, associated with the radial and angular directions, respectively.

The direction $\hat{\mathbf{n}}$ is not fixed, but rotates as the WD orbits the cluster centre with period $P_{\rm WD}$. In general, we assume that the timescale of the cluster tide, $\tau_{\rm sec}$, is much longer than $P_{\rm WD}$ (see Sect.~\ref{sec:discussion} for the verification). Consequently, the comet responds not to the instantaneous orientation of
$\hat{\mathbf{n}}$, but to its average over many WD orbits, and thus $\mathbf{T}$ must itself be averaged over the WD's orbit, assumed to be circular for simplicity. Hence, we obtain
\begin{equation}\label{eq:averagedtensor}
    \langle \mathbf{T} \rangle = \left(\frac{T_{rr} + T_{\theta\theta}}{2} \right)\mathbf{I} + \left(\frac{T_{\theta \theta} - T_{rr}}{2}\right)\hat{\mathbf{z}}\hat{\mathbf{z}}^{\rm T},
\end{equation} 
where $\hat{\mathbf{z}}=\mathbf{L_{\rm WD}}/L_{\rm WD}$ is the normal vector to the WD orbit. Since the potential is spherical, the force is central, and $\mathbf{L_{\rm WD}}$ is conserved and $\hat{\mathbf{z}}$ fixed (Appendix \ref{sc:appendix1} for details).

Let us now suppose that a comet orbits at position $\mathbf{r}$ with respect to its star. It follows that the potential of the cluster tide, defined as $\Phi_{\rm CT} = \frac{1}{2}\mathbf{r^T}\langle\mathbf{T}\rangle\mathbf{r}$ is,
\begin{equation}\label{eq:tidalpotential}
    \Phi_{\rm CT} = \frac{1}{4}\left(T_{rr} + T_{\theta\theta}\right)\,r^2 + \frac{1}{4}\left(T_{\theta\theta} - T_{rr}\right)\left(\mathbf{r}\cdot \hat{\mathbf{z}}\right)^2.
\end{equation}

Now, we can obtain the full secular, perturbing Hamiltonian $\hat{\mathcal{H}}$ by also averaging $\Phi_{\rm CT}$ along the Keplerian orbit of the comet (Appendix \ref{sc:appendix2} for more details), arriving at the following expression in terms of the Campbell orbital elements:

\begin{equation}\label{eq:hamiltoniancampbell}
\begin{aligned}
    \hat{\mathcal{H}} = \langle \Phi_{\rm CT} \rangle =&\frac{a^2}{4}(T_{rr} + T_{\theta\theta})\left(1+\frac{3}{2}e^2\right) \\&+ \frac{a^2}{4}C\sin^2{I}\left[(1-e^2) + 5e^2\sin^2{\omega}\right],
\end{aligned}
\end{equation} where $C = (T_{\theta\theta} - T_{rr})/2$, and $a$, $e$, $I$, and $\omega$ are the semi-major axis, eccentricity, inclination, and argument of the periastron of the elliptical cometary orbit. This double-averaged Hamiltonian can be regarded as a special case of that developed by \citet{Hamilton2019a, Hamilton2019b} for binaries in stellar clusters.

Only the second term of Eq.~\eqref{eq:hamiltoniancampbell} (hereafter, $\hat{\mathcal{H}}_\omega$) drives changes in the angular momentum $L$, since the first is angle-independent\footnote{{The first term exerts no torque but adds an apsidal precession, which matters only for LAWD~18 and LAWD~19, and only for their secular rates (see Appendix~\ref{app:isotropic}).}}. Hence, we can rewrite $\hat{\mathcal{H}}_\omega$ in terms of the \citet{Delaunay1861} action-angle variables,
\begin{equation}\label{eq:hamiltoniandelaunay}
\begin{aligned}
    \hat{\mathcal{H}}_\omega = \frac{C}{4(GM_{\rm WD})^2}\left(\frac{\Lambda^2}{L^2}\right)(L^2-L_z^2)\left[L^2+5(\Lambda^2 - L^2)\sin^2{\omega} \right],
\end{aligned}
\end{equation}
where $\Lambda = \sqrt{GM_{\rm WD\,} a}$ with $M_{\rm WD}$ being the mass of the WD; $L = \Lambda \sqrt{1-e^2}$; and $L_z=L\cos{I}$. Subsequently, by applying the Hamilton's equations to $\hat{\mathcal{H}}_{\omega}$, we obtain
\begin{equation}\label{eq:ldot}
\begin{aligned}
    \dot{L} =-\frac{5C}{4(GM_{\rm WD})^2}\left(\frac{\Lambda^2}{L^2}\right)(\Lambda^2-L^2)(L^2 - L_z^2)\sin(2\omega),
\end{aligned}
\end{equation}
whilst
$\dot{\Lambda} = -{\partial{\hat{\mathcal{H}}}_{\omega}}/{\partial \mathcal{M}}=0$,
and $\dot{L_z} = -{\partial{\hat{\mathcal{H}}}}_{\omega}/{\partial{\Omega}}=0$ because neither the mean anomaly $\mathcal{M}$ nor the longitude of the ascending node $\Omega$ appear in the expression of $\hat{\mathcal{H}}_\omega$. As a consequence, $\Lambda$ and $L_z$ are conserved, and by their definition and the non-conservation of $L$ it follows that $e$ and $I$ vary interchangeably over the secular timescale, analogously to the Lidov-Kozai effect \citep{vonZeipel1910, Lidov1962, Kozai1962}. Equation \eqref{eq:ldot}
 shares the general form of that derived for the Galactic tide \citep[e.g. Eq. 4 in][]{Pham2024}, with the Galactic factor $4\pi G \rho_0$ sitting, with the same sign, in our cluster factor $C$, thus indicating that the difference between them is in magnitude. 

Interpreting the potential now in terms of the density profile, $C=\left[\Phi'(R)/R - \Phi''(R)\right]/2$ can be expressed as
\begin{equation}
\begin{aligned}
    C = 4\pi G\left[\dfrac{\bar{\rho}_{\rm enc}(R) - \rho(R)}{2}\right],
\end{aligned}
\end{equation}
$\rho(R)$ being the local density at WD location and $\bar{\rho}_{\rm enc}(R)$ the mean density inside the radius $R$.

For convenience, we define the effective density $\rho_{\rm eff} = \left[\bar{\rho}_{\rm enc}(R) - \rho(R)\right]/2$
, and hence we get that the form of the cluster tide matches that of the Galactic tide described in \citet{Heisler1986} if we replace the uniform density $\rho_0$ with $\rho_{\rm eff}$. Thus, $\rho_{\rm eff}$ measures the contrast between the mean enclosed density and the local density, and therefore characterises the strength of the cluster tidal field at the WD location.

It is clear that, in contrast to the $\dot{L}$ derived in \citet{Heisler1986} which scales linearly with the local density $\rho_0$, in the cluster case there is a more complex trade-off between the mean density interior to the WD location and the local density there. Hence, the tidal force will be favoured in more concentrated clusters than in the sparse ones.

For the Hyades, we computed $\rho_{\rm eff}$ as a function of $R$, as can be seen in the top panel of Fig.~\ref{fig:rhoeffacrit}. To that end, we used the last 2000 MCMC walkers of the profile of Zabihi et al. (in prep.). {We evaluated the profile only at $R \geq 0.43$~pc, the distance of the innermost member in their sample, to avoid extrapolating it towards the cluster centre.} We also performed the same computations shown in Fig.~\ref{fig:rhoeffacrit} using the \citet{Evans2022} density profile with the \citet{Lodieu2019} cluster centre. Because the Zabihi et al. (in prep.) profile of the Hyades is more centrally concentrated, we get a $\rho_{\rm eff}$ that is approximately five times higher with this new profile, with the peak shifted by $\sim1$~pc closer to the cluster centre relative to \citet{Evans2022}. We adopted the Zabihi et al. profile throughout the remainder of the paper since it is more realistic by taking into account the mass of unresolved binaries.

\begin{figure}[h]
    \centering
\includegraphics[width=0.49\textwidth]{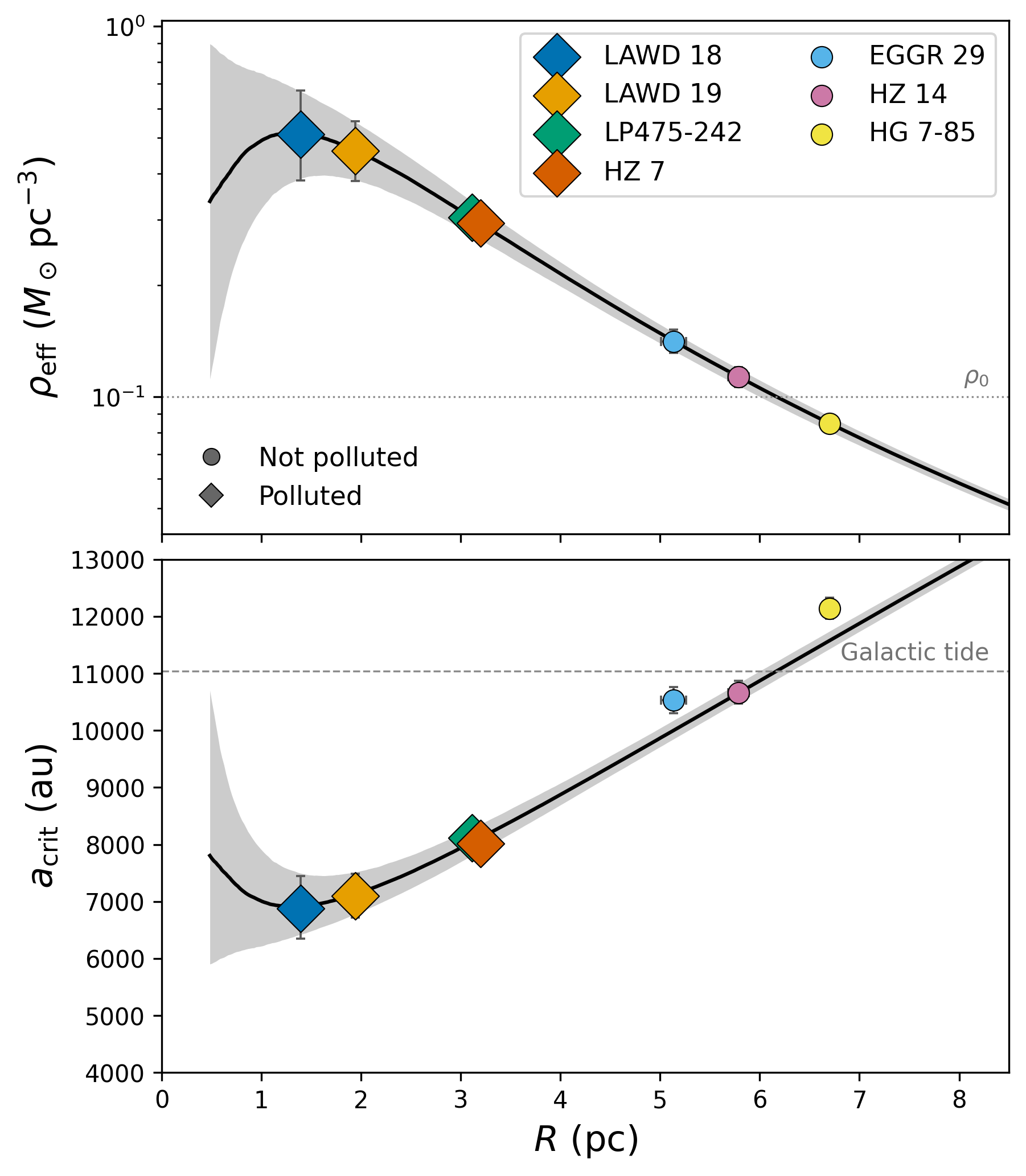}
    \caption{Upper panel, strength of the cluster tidal field at the WD location, $\rho_{\rm eff}$, as a function of the distance to the cluster centre $R$ (pc). Lower panel, same for the critical semi-major axis above which the loss cone is filled, $a_{\rm crit}$.
     The seven known Hyades WDs within the tidal radius are shown for reference (polluted WDs as diamonds and non-polluted WDs as circles). The grey shaded region indicates the $1\sigma$ interval derived from the final 2000 MCMC walkers. The solid line is for the fiducial $M_{\rm WD}=0.7$~$M_\odot$. For comparison, we show in both panels as a dashed line the uniform density and the Galactic-tide value for a $M_{\rm WD}=0.7$~$M_\odot$ star, as obtained by \citet{Pham2024}.}
    \label{fig:rhoeffacrit}
\end{figure}

\subsection{Comet injection rate}\label{sec:injection}
In order to reach the WD Roche radius $q_{\rm crit}$, a comet must have a sufficiently low angular momentum $L_{\rm crit} = (2GM_{\rm WD}q_{\rm crit})^{1/2}$ \citep{Hills1981}. We adopted $q_{\rm crit}\approx 1$~R$_{\odot}$. Orbits with \(L\leq L_{\rm crit}\), whose pericentres lie within the WD disruption radius, define the loss cone. If the change in angular momentum is sufficiently large ($\Delta L> L_{\rm crit}$), the comet can be driven within the loss cone and be tidally disrupted within a single orbit (the filled-loss-cone regime). Otherwise, multiple weaker tidal perturbations are required to reduce its pericentre to $q_{\rm crit}$  (the empty-loss-cone regime). 

To obtain the comet injection rate in each regime, we adopted the formulation of \citet{Heisler1986} with our tailored $\rho_{\rm eff}$. For the empty-loss-cone regime, the resulting injection rate, $\Gamma _e$, is
\begin{equation}\label{eq:emptylosscone}
    \Gamma _e(\Lambda)\,d\Lambda = \frac{160\pi^3G\rho_{\rm eff}}{3}\frac{L_{\rm crit}\Lambda^4}{(GM_{\rm WD})^2}\mathcal{F}(\Lambda, L_{\rm crit})d\Lambda,
\end{equation}
whilst the injection rate in the filled-loss-cone regime is
\begin{equation}\label{eq:filledlosscone}
    \Gamma_f(\Lambda)d\Lambda = 4\pi^2(GM_{\rm WD})^2\frac{L_{\rm crit}^2}{\Lambda^3}\mathcal{F}(\Lambda, L_{\rm crit})d\Lambda,
\end{equation}
where $\mathcal{F}(\Lambda, L_{\rm crit})$ is the distribution function of comets in the Oort cloud (i.e. number of comets per volume in the phase space).

{Since the first term of Eq.~\eqref{eq:hamiltoniancampbell} does not depend on $\omega$, it does not contribute to $\dot{L}$; as $C>0$, Eq.~\eqref{eq:ldot} gives $\dot{L}<0$ exactly when $\sin2\omega>0$, for any inclination, as for the Galactic tide \citep[][Eq.~21]{Heisler1986}. The additional apsidal precession induced by the first term affects only the secular rates (Appendix~\ref{app:isotropic}).}

If we equate $\Gamma_e = \Gamma_f$, we can solve for $a$, thus obtaining the critical semi-major axis ($a_{\rm crit}$) above which the loss cone is filled. That is,
\begin{equation}\label{eq:acrit}
    a_{\rm crit} = \left(\frac{3}{20\sqrt{2}\pi}\frac{M_{\rm WD}\sqrt{q_{\rm crit}}}{\rho_{\rm eff}}\right)^{2/7}.
\end{equation}

We show in the bottom panel of Fig.~\ref{fig:rhoeffacrit} the result of evaluating $a_{\rm crit}$ as a function of $R$. The solid black line represents the result for a fiducial $M_{\rm WD} = 0.7$~M$_{\odot}$, corresponding to the median mass of the Hyades WDs. For comparison, we also show as a dashed line the value expected from the Galactic tide for the same $M_{\rm WD}$, as obtained by \citet{Pham2024}. The cluster tidal field produces substantially lower values of $a_{\rm crit}$ than the Galactic tide for WDs located within $5$~pc of the cluster centre. We subsequently evaluate each observed WD using its cluster-centric radius $R$ and individual mass, finding that the four polluted WDs in our sample have substantially lower $a_{\rm crit}$ values than the non-polluted ones. 

To obtain the total comet injection rate due to the cluster tide $\Gamma_{\rm tot}$, we used the distribution function $\mathcal{F}(\Lambda, L_{\rm crit})$ of \citet{Pham2024} (Eqs. 19 and 20 in their work), computed under the assumption that the comets in the exo-Oort cloud follow a thermal distribution of eccentricities. Under this assumption, $\mathcal{F}(\Lambda, L_{\rm crit}) = \mathcal{F}(\Lambda)$. Hence, the distribution function depends on the density profile of the cloud $n(a)$, which simulations predict to follow a power law, $n(a) \propto a^{-\lambda}$ \citep{Leto2008, Higuchi2015}. 

The exponent $\lambda$ typically takes values between 2 and 4 \citep{OConnor2023}, with $\lambda= 3.5$ commonly adopted as a fiducial value for the Solar Oort cloud \citep{Duncan1987, Vokrouhlick2019}. We adopted $\lambda = 4$, as obtained by \citet{OConnor2023} in their study on how stellar evolution reshapes the Oort cloud distribution function.  We consider this the most appropriate choice, given that the progenitors of the Hyades WDs are expected to have undergone substantial mass loss. Substituting $\mathcal{F}(\Lambda)$ into Eqs.~\eqref{eq:emptylosscone} and \eqref{eq:filledlosscone}, we then obtain $\Gamma_{\rm tot}$ by solving the integral
\begin{equation}\label{eq:total_rate}
    \Gamma_{\rm tot} = \int_{\Lambda_1}^{\Lambda_{\rm crit}}\Gamma_{\rm e}(\Lambda)\, d\Lambda + \int_{\Lambda_{\rm crit}}^{\Lambda_2}\Gamma_{\rm f}(\Lambda)\, d\Lambda,
\end{equation}
where $\Lambda_1 = (GM_{\rm WD}a_1)^{1/2}$, $\Lambda_2 = (GM_{\rm WD}a_2)^{1/2}$, and $\Lambda_{\rm crit} = (GM_{\rm WD}a_{\rm crit})^{1/2}$ \citep{Pham2024}. Here $a_1$ and $a_2$ are the inner and outer bounds of the exo-Oort cloud. 

In order to estimate $a_2$, we adopted the Hill radius of the WD in the cluster potential as a physically motivated upper limit,
\begin{equation}
a_2 = R\left[\frac{M_{\rm WD}}{3M_{\rm encl}(R)}\right]^{1/3},
\end{equation}
where $M_{\rm encl}$ is the mass enclosed within the cluster-centric radius $R$. The choice of $a_1$, however, is less straightforward. For the Solar Oort cloud, values in the range $1000-3000$~au are commonly adopted \citep{Duncan1987, Vokrouhlick2019, Levine2023, Obidowski2025, Torres2026a}. Here, we adopted $a_1 = 3000$~au following \citet{Pham2024}. The precise choice has only a modest impact on our results: as noted by \citet{OConnor2023}, variations in $a_1$ affect the resulting injection and accretion rates by at most a factor of 4.

\subsection{Mass accretion rate}\label{sc:mass_accretion}

An estimate of the total mass accretion rate, $\dot{M}_Z^{\rm tot}$, can be obtained by assuming that the exo-Oort-cloud is analogous to that of the Solar System (with total mass $M_{\rm OC}=2M_{\oplus}$ and number of comets $N_{\rm OC} = 10^{11}$), and accounting for two depletion processes affecting the total comet injection rate $\Gamma_{\rm tot}$: cluster-driven depletion, quantified by $f_{\rm cluster}$, and comet loss during stellar evolution, quantified by $f_{\rm AGB}$. The resulting mass accretion rate $\dot{M}_Z^{\rm tot}$ is then,
\begin{equation}\label{eq:accretion_rate}
    \dot{M}_{Z}^{\rm tot} = \Gamma_{\rm tot}\frac{M_{\rm OC}}{N_{\rm OC}}f_{\rm cluster}f_{\rm AGB}.
\end{equation}

For the cluster correction, $f_{\rm cluster}$, \citet{Obidowski2025} showed that close stellar encounters can truncate the outer regions of Oort clouds, with the surviving fraction, $f_{\rm cluster}$, depending on the time over which the Oort cloud and cluster coexist. For an age comparable to that of the Hyades \citep[$650\pm70$~Myr;][]{Martin2018}, they find $f_{\rm cluster}\sim0.1$--$0.2$. Since their calculations assume an open cluster about ten times denser than the Hyades, applying these results here provides a conservative, worst-case estimate that we adopted. For us, $f_{\rm cluster}\approx0.1$, corresponding to an order-of-magnitude reduction. For the second correction,  we took a conservative approach as well, and adopted $f_{\rm AGB}\approx0.1$ to account for comet loss during post-main-sequence evolution. This is consistent with the substantial depletion predicted by \citet {OConnor2023}, where $\sim 90\%$ of exo-Oort-cloud comets are ejected during the AGB phase, while for \citet{Levine2023} the ejection fraction is closer to 70$\%$. 


In Table \ref{tab:tidalfinalresults}, we show the resulting $a_{\rm crit}$, $\Gamma_{\rm tot}$, and $\dot{M}_{Z}^{\rm tot}$ for each WD observed in the Hyades. We also provide the comet injection and mass accretion rates in the filled loss cone regime  ($\Gamma_f$, $\dot{M}_Z^f$), which we refer to hereafter as the instantaneous rates.  The corresponding empty loss-cone values, which can be obtained by subtracting the filled loss-cone values from the total, are referred to as the secular rates.

\begin{table*}
\centering
\caption{\label{tab:tidalfinalresults} Cluster tide parameters with predicted and observed accretion rates.}
\setlength{\tabcolsep}{7.5pt}
\small
\begin{tabular}{lcccccccc}
\hline\hline
Name & $R$ & $\rho_{\mathrm{eff}}$ & $a_{\mathrm{crit}}$ & $\Gamma_f$ & $\Gamma_{\mathrm{tot}}$ & $\dot{M}_Z^f$ & $\dot{M}_Z^{\rm tot}$ & $\dot{M}_Z^{\rm obs}$ \\
 & (pc) & ($M_{\odot}\,\mathrm{pc}^{-3}$) & ($10^{3}$\,au) & ($10^{3}$~Myr$^{-1}$) & ($10^{3}$~Myr$^{-1}$) & ($10^{6}$~g~s$^{-1}$) & ($10^{6}$~g~s$^{-1}$) & ($10^{6}$~g~s$^{-1}$) \\
\hline
LAWD 18   & $1.39^{+0.10}_{-0.11}$ & $0.51^{+0.16}_{-0.13}$    & $6.9 \pm 0.6$    & $26 \pm 7$     & $100 \pm 20$   & $1.0 \pm 0.3$ & $3.8 \pm 0.8$ & $7.1 \pm 0.6$   \\
LAWD 19   & $1.94^{+0.13}_{-0.13}$ & $0.46^{+0.09}_{-0.08}$    & $7.1 \pm 0.4$    & $23 \pm 4$     & $93 \pm 13$    & $0.87 \pm 0.17$    & $3.5 \pm 0.5$ & $0.12 \pm 0.03$ \\
LP 475-242 & $3.11^{+0.07}_{-0.08}$ & $0.30 \pm 0.03$           & $8.1 \pm 0.3$    & $14.7 \pm 1.6$ & $66 \pm 6$     & $0.55 \pm 0.06$     & $2.5 \pm 0.2$ & \dots\tablefootmark{a}       \\
HZ 7      & $3.20^{+0.08}_{-0.09}$ & $0.29 \pm 0.03$           & $8.0 \pm 0.2$    & $14.8 \pm 1.6$ & $66 \pm 5$     & $0.56 \pm 0.06$     & $2.5 \pm 0.2$ & $0.7 \pm 0.1$   \\
EGGR 29   & $5.13^{+0.12}_{-0.12}$ & $0.141 \pm 0.010$         & $10.5 \pm 0.2$   & $6.2 \pm 0.5$  & $34 \pm 2$     & $0.236 \pm 0.018$ & $1.28 \pm 0.08$  & $<0.235$        \\
HZ 14     & $5.79^{+0.10}_{-0.09}$ & $0.113 \pm 0.007$         & $10.7 \pm 0.2$   & $5.5 \pm 0.4$  & $29.8 \pm 1.6$ & $0.207 \pm 0.013$ & $1.13 \pm 0.06$  & \dots\tablefootmark{b}           \\
HG 7-85   & $6.70^{+0.08}_{-0.09}$ & $0.085^{+0.005}_{-0.004}$ & $12.13 \pm 0.19$ & $3.8 \pm 0.2$  & $22.2 \pm 1.0$ & $0.142 \pm 0.008$ & $0.84 \pm 0.04$   & $<0.235$        \\
\hline
\end{tabular}
\tablefoot{$R$ is the distance to the cluster centre; $\rho_{\rm eff}$, the effective density; $a_{\rm crit}$, the critical semi-major axis (Eq.~\eqref{eq:acrit}); $\Gamma_{\rm f}$ and $\Gamma_{\rm tot}$, the instantaneous (filled loss cone) and total exocomet injection rates (Eqs.~\eqref{eq:filledlosscone} and \eqref{eq:total_rate}); and $\dot{M}_Z^{\rm f}$ and $\dot{M}_Z^{\rm tot}$, the corresponding mass accretion rates (Eq.~\eqref{eq:accretion_rate}). The observed rates, $\dot{M}_Z^{\rm obs}$, were derived from the Si diffusion fluxes of Sahu et al. (in prep.), assuming a CI-chondritic composition (Sect.~\ref{sec:comparison}). Uncertainties are statistical only.
\tablefoottext{a}{The DBAZ spectral type of this polluted WD prevents the estimation of an accretion rate under the steady-state assumption, owing to its longer diffusion timescales.}
\tablefoottext{b}{No UV spectroscopy available.}}
\end{table*}

As can be seen, $\dot{M}_Z^{\rm tot} > 10^6$~g s$^{-1}$ for most of the WDs, with HG 7-85, an unpolluted object, as the sole exception. These $\dot{M}_Z^{\rm tot}$ values are only about one order of magnitude below the median value found by \citet{Williams2024} for H-rich WDs ($7.7\times 10^7$~g s$^{-1}$), while remaining above the UV detection threshold of $\gtrsim 10^5$~g s$^{-1}$ \citep{Koester2014, Blouin2022}.

The four polluted WDs are also those with the highest cluster-tide-induced accretion rates; they were also shown in Fig.~\ref{fig:rhoeffacrit}. However, we caution against immediately interpreting this ordering causally, since the uncertainties provided in Table \ref{tab:tidalfinalresults} are purely statistical, while astrophysical systematics such as those related to the formation efficiency of the Oort cloud are poorly constrained (Sect.~\ref{sec:discussion}).

\subsection{Comparison with UV observations}\label{sec:comparison}
Fortunately, observational measurements are available against which we can offer limited comparison with our estimates. Sahu et al. (in prep.) provide $\log{\rm Si}$ diffusion fluxes for LAWD 18 ($5.88 \pm	0.04$~dex), LAWD 19 ($4.12\pm 0.09$~dex), HZ 7 ($4.87\pm 0.06$~dex), as well as upper limits for EGGR 29 and HG 7-85 ($\lesssim 4.40$~dex). We can scale these fluxes to a total mass accretion rate by assuming a given composition of the accreted material. Although only Si was detected in these atmospheres, the C upper limits favour a more likely carbonaceous, Ivuna-type (CI) chondritic composition. We therefore estimate the observed accretion rate, $\dot{M}_{Z}^{\rm obs}$, assuming the Si mass fraction for CI-chondrites \citep[$10.7\%$;][]{Lodders2025}, and report the resulting values in Table \ref{tab:tidalfinalresults}.

As can be seen, the predicted and observed pollution rates agree to within $\sim 1$~dex for LAWD 18 and HZ 7, and within $\sim1.5$~dex for LAWD 19 when using $\dot{M}_Z^{\rm tot}$. Even when considering only the instantaneous accretion rates, $\dot{M}_Z^f$, the agreement remains within $\sim1$~dex.  The accretion rate for the DBAZ WD LP 475-242 is more difficult to constrain, with only one published abundance measurement, $\log{\rm Ca/He} = -9.2 \pm 0.2$ \citep{Zuckerman2013}. Its DBAZ atmospheric composition, however, prevents us from deriving a robust estimate of $\dot{M}_{Z}^{\rm obs}$.

We also note that far UV (FUV) spectroscopy is not available for HZ 14, and thus its pollution status remains uncertain given its high effective temperature $T_{\rm eff}$ $( \approx 26\, 600$~K). Conversely, even though EGGR 29 and HG 7-85 are comparatively cooler ($T_{\rm eff}\approx 15\,100$ and $14\,300$~K, respectively), Sahu et al. (in prep.) found no evidence of photospheric metals in either star. Interestingly, they are the most massive WDs of the sample, with $M_{\rm WD}\approx 0.83$~$M_{\odot}$, consistent with the observed paucity of pollution among high-mass WDs \citep{McCleery2020, Brien2024, OuldRouis2024}.

In addition, we also note that EGGR 29 has been suggested to be the remnant of a blue straggler based on its peculiar location along the WD cooling tracks relative to the other Hyades WDs \citep{Pasquini2023}. Blue stragglers are thought to result from mass transfer or mergers in close binary systems \citep{Mathieu2025}, and thus many of the assumptions regarding the disruption or depletion of the cometary reservoir may not apply here, explaining the absence of detectable pollution in EGGR 29.

\section{Stellar flybys}\label{sec:results}

\subsection{Linear orbit approximation}\label{sc:linearapproximation}
To assess whether close stellar encounters may provide a relevant source of perturbations in a cluster environment that could lead to pollution, we reconstructed the recent encounter history of each WD in the Hyades cluster. 
With the aim of identifying close encounters, we performed a linear propagation of the WD orbits following the formalism of \citet{Bailer2015}, assuming that both the WDs and the field stars move with a constant relative velocity $\mathbf{u}$ over the integration interval. We therefore only consider the relative position $\mathbf{r}$ and velocity between each WD--star pair in the field: $\mathbf{r} = \mathbf{r}_{\rm WD} - \mathbf{r}_{\ast}$, and $\mathbf{u} = \mathbf{u}_{\rm WD} - \mathbf{u}_{\ast}$. Minimising the separation with respect to time yields the time of closest approach $t_{\rm min} = -\mathbf{r_0}\cdot\mathbf{u}/u^2$, and the corresponding minimum separation $d_{\rm min} = |\mathbf{r_0} + \mathbf{u}t_{\rm min}|$.

For our study, we propagate the trajectories $1$~Myr backwards. A shorter time window would be insufficient, since the time a comet in the filled-loss-cone regime needs to reach the WD Roche radius is of the order of its orbital period ($\sim 1$~Myr for a comet with $a=10^4$~au). In contrast, a longer time span would lead to a substantial growth of the uncertainties in the propagation of the initial conditions, in particular, those associated with the RVs, which dominate the error budget, therefore limiting the reliable identification of encounters within $1-2$~pc of the WD \citep[e.g.][]{GrageraMas2025, PerezCouto2026}.

We further note that the linear orbit approximation is appropriate for the problem considered here. The acceleration due to the cluster mass enclosed within the orbit of the WD closest to the cluster centre is $\approx 8\times 10^{-2}$~pc~Myr$^{-2}$.  Over 1 Myr, the resulting deviation from linear motion due to orbital curvature is therefore only of the order of $\approx 4\times 10^{-2}$~pc, corresponding to about $2\%$ of the encounter-distance threshold adopted below, and can thus be safely neglected.

\subsection{Impulse approximation}

Our analysis focuses on strong stellar flybys capable of filling the loss cone of comets at small semi-major axes.  Assuming that the period of the comet is much longer than the duration of the encounter (impulsive regime), a close-passing star imparts to the comet an impulsive velocity $\Delta V$ which is perpendicular to its orbit. This impulse, averaged over all the comets with semi-major axis $a$ gives 
\begin{equation}
    \langle \Delta V\rangle = \frac{3aGM_{\ast}}{v_{\rm rel}d_{\rm min}^2},
\end{equation}
thus defining a new space of velocities called the smear cone, which occupies a fraction of the velocity space equal to $F_s = \langle \Delta V\rangle ^2/(2V_c)^2$,
where $V_c$ is the average orbital velocity of those comets \citep{Hills1981}. Note that the strength of a flyby is a sensitive function of $d_{\rm min}$, the relative velocity $v_{\rm rel}$, and the mass of the passing star $M_{\ast}$.

If the smear cone is larger than or equal to the loss cone for a certain $a$, which subtends a fractional angular area of $F_{\rm q_{\rm crit}} = 2q_{\rm crit}/a$, the loss cone becomes saturated. In this regime there is no depletion of comets from that region of space, and the fraction reaching the WD Roche radius is therefore simply $F_{\rm q_{\rm crit}}$.

In practice, we used the corrected impulse $\langle \Delta V\rangle_{\rm corr}$ = $\langle \Delta V\rangle A(x_a)^{1/2}$, where $x_a = \omega \tau_{\rm enc} = 2\pi d_{\rm min}/P_av_{\rm rel}$ is the adiabatic parameter, and $A(x_a) = (1 + x_a^2)^{-3/2}$ is the \citet{Weinberg1994a} adiabatic correction \citep{Gnedin1999}. Here $P_a$ is the orbital period of a comet with semi-major axis $a$. The square root arises from the fact that $A(x_a)$ was originally defined as a correction to the energy change, rather than to the velocity impulse itself.
By definition, $A(x_a)\approx 1$ in the impulsive regime ($x_a \ll 1$), and it monotonically approaches $A(x_a)\approx 0$ when it is adiabatic ($x_a \gg 1$). It must therefore be evaluated separately for each encounter.

\subsection{Results from \textit{Gaia}-based flybys}\label{sec:gaia_based_flybys}

We applied the linear orbit propagation described in Sect.~\ref{sc:linearapproximation} to the seven Hyades WDs and the field stars in the catalogue described in Sect.~\ref{subsec:field_sample}, using $10\,000$ MC realisations drawn from the 5x5 covariance matrix of the \textit{Gaia} astrometric parameters, with the RV sampled independently from a Gaussian distribution. 

As a first filter, we selected encounters with at least $50\%$ of the MC orbits within $d_{\rm min} < 2$~pc. This resulted in 139 encounters with 104 different stars, after excluding one WD and a few sources lacking $G_{\rm BP} - G_{\rm RP}$ colour. All remaining perturbers are main-sequence stars, 22 of which are Hyades members. Secondly, we estimated the masses of the candidate perturbing stars by cubic-spline interpolation of the de-reddened colour $(G_{BP} - G_{RP})_0$ using the updated \citet{PecautMamajek2013} tables\footnote{\url{https://www.pas.rochester.edu/~emamajek/EEM_dwarf_UBVIJHK_colors_Teff.txt}}. To correct for extinction and reddening, we used the \texttt{dustmaps} package \citep{Green2018} together with the \citet{Edenhofer2024} dust extinction maps.

Then, for each flyby, we used Brent's algorithm \citep{Brent1973} as implemented in \texttt{scipy} \citep{SciPy2020} to solve for the value of $a$ at which $\langle \Delta V \rangle_{\rm corr} - \sqrt{8q_{\rm crit}/a}\,V_c=0$ \citep[the ][filled loss-cone criterion, $F_s \geq F_{q_{\rm crit}}$, is satisfied]{Hills1981} across 2000 realisations. We adopted the median of the solutions as the critical semi-major axis of the flyby, $a_{\rm crit}^{\ast}$. Only flybys whose $a_{\rm crit}^{\ast}$ lies within the exo-Oort cloud ($a_1 < a_{\rm crit}^{\ast} < a_2$) in at least $95\%$ of the realisations are considered capable of significantly perturbing the cloud.  This criterion is met by $41$ (37 different stars) of the $139$ encounters, leaving between 3 and 8 significant flybys per WD.
Table~\ref{tab:flybysresults} lists the number of such encounters for each WD, together with the $a_{\rm crit}^{\ast}$
of its strongest flyby. In Table \ref{tab:encounters}, we provide further details for all these encounters, including their impact parameters and the spectral type of each flyby as provided in the SIMBAD database \citep{Wenger2000}.

Almost all of the previously identified Hyades flybys (20 out of 22, or $90\%$) are strong enough to fill the loss cone, while only $\sim 20\%$ of the field star flybys are capable of doing the same.

Taking into account that the diffusion of comets due to stellar flybys peaks around $a_{\rm crit}$, \citet{OConnor2023} demonstrated that,  for $\lambda = 4$, the total injection rate induced by an individual flyby can be approximated as  $\Gamma_{\rm tot,i}^{\ast} \sim \Gamma_{\rm tot}\left(a_{\rm crit}/a_{\rm crit,i}^{\ast}\right)^{7/2}$, providing an order-of-magnitude estimate of the accretion rate associated with each flyby $i$ without requiring a separate calculation of the full diffusion process.

Since adding up the effect of $\sim 5$ close encounters per WD and per Myr, some of which may overlap in time, could overestimate the accretion rate, we adopted the contribution from the strongest flyby (i.e. that with the lowest $a_{\rm crit}^\ast$) and the sum of flyby contributions as lower and upper bounds, respectively, on $\Gamma_{\rm tot}^{\ast}$ and $\dot{M}_Z^\ast$. The resulting bounds for each WD are provided in Table \ref{tab:flybysresults}. In comparison, the accretion rates driven by the cluster tide (Table \ref{tab:tidalfinalresults}) are at least a factor of about four or more, and typically about an order of magnitude, higher than those induced by stellar flybys. {This result agrees with the conclusions of \citet{Heisler1986}, who found stellar encounters to be subdominant to the smooth Galactic tide in delivering comets from the Solar Oort cloud.}

\begin{table}
\caption{Flyby statistics and flyby-induced rates.}
\label{tab:flybysresults}
\centering
\begin{tabular}{lcccc}
\hline\hline
Name & $N_{\rm flybys}$ & $a^{\rm min}_{\rm crit}$ & $\Gamma^{*}_{\rm tot}$ & $\dot{M}^{*}_{Z}$ \\
 & & ($10^{4}$\,au) & ($10^{3}$\,Myr$^{-1}$) & ($10^{5}$\,g\,s$^{-1}$) \\
\hline
LAWD 18    & 6 & 1.37 & 9--21     & 3--8      \\
LAWD 19    & 5 & 1.51 & $\sim$7   & $\sim$2.5 \\
LP 475-242 & 3 & 5.0  & 0.1--0.2  & 0.04--0.07 \\
HZ 7       & 4 & 2.1  & 2--5      & 0.9--2    \\
EGGR 29    & 8 & 2.1  & 3--7      & 1--2      \\
HZ 14      & 7 & 2.7  & 1--2      & 0.4--0.8  \\
HG 7-85    & 8 & 2.2  & 3--6      & 1--2      \\
\hline
\end{tabular}
\tablefoot{$N_{\rm flybys}$ is the number of flybys able to fill the loss cone (Sect.~\ref{sec:gaia_based_flybys}); $a^{\rm min}_{\rm crit}$ is the critical semi-major axis of the strongest flyby (Table~\ref{tab:encounters}); $\Gamma^{*}_{\rm tot}$ and $\dot{M}^{*}_{Z}$ are the comet injection rate and the total mass accretion rate induced by flybys, given as lower and upper bounds from the strongest flyby and from the sum of all flybys, respectively. For LAWD~19 the strongest flyby dominates, so both bounds coincide.}
\end{table}

\section{Discussion}\label{sec:discussion}

Throughout this paper, we showed that cluster tides are an efficient mechanism for polluting WDs even in a loose, dissolving cluster like the Hyades.  The analytic model presented here shows that the injection of exo-Oort-cloud comets driven by the cluster tidal field can account for the atmospheric pollution observed in the three known DAZ WDs within the cluster. 

The comparison with stellar encounters further strengthens this picture. We showed that several close flybys can occur within a Myr, and since their effects may overlap, simply summing their individual contributions is likely to overestimate the resulting accretion rate. We therefore bracket the flyby contribution between that of the single strongest encounter and the combined contribution of all encounters. Even under this deliberately generous upper-limit estimate, the accretion rates associated with stellar flybys remain at least a factor of four below those produced by the cluster tidal field (Tables \ref{tab:tidalfinalresults} and \ref{tab:flybysresults}), indicating that the smooth cluster potential could be the dominant external driver of comet injection in the Hyades.

Our results, however, rely on a number of assumptions that have been carefully justified throughout this work, although some require further testing. In particular, in deriving the results presented in Sect.~\ref{sec:dynamics}, and especially when performing the double averaging of the Hamiltonian, we assumed that the orbital periods of both the comet ($P_{\rm comet}$) and the WD  ($P_{\rm WD}$)  are much shorter than the secular timescale of the cluster tide (\(\tau_{\rm sec}\)). If we define $\tau_{\rm sec}$ as the time needed for the cluster tide {to change $L$ by an amount comparable to $\Lambda$,} a lower bound of $\tau_{\rm sec}$ can be obtained straightforwardly from
\begin{equation}\label{eq:tsec}
    \tau_{\rm sec}^{\rm min} = \frac{\Lambda}{|\dot{L}|_{\rm max}} = \frac{\Lambda}{5\pi Ga^2\rho_{\rm eff}},
\end{equation}
where $|\dot{L}|_{\rm max}$ is the maximum possible rate of change of $|L|$, obtained by setting $e^2 = \sin^2{I}=\sin{2\omega} = 1$ in Eq. \eqref{eq:ldot}. Evaluating Eq.~\eqref{eq:tsec} at $a = a_{\rm crit}$ for each WD, and assuming circular orbits for $P_{\rm comet}$ and $P_{\rm WD}$, we find that $\tau_{\rm sec}^{\rm min}$ ranges from 200 to 700~Myr, with $\tau_{\rm sec}^{\rm min}/P_{\rm comet}\sim 400$ and $\tau_{\rm sec}^{\rm min}/P_{\rm WD}\sim 8$.  The ratios confirm that this hierarchy of timescales is indeed satisfied, supporting the validity of the double-averaging approximation adopted in Sect.~\ref{sec:dynamics}. {The apsidal precession rates (Appendix~\ref{app:isotropic}) are set by the same cluster tide as $\dot{L}$ and are therefore of order $1/\tau_{\rm sec}^{\rm min}$, except very close to $e=1$, so the same hierarchy applies to the precession timescale.}

The three polluted DA WDs in the Hyades, LAWD 18, LAWD 19, and HZ 7, have observationally inferred accretion rates that are broadly consistent with our predictions, agreeing within \(\sim1\)–\(1.5\) dex. Their $\tau_{\rm cool}$ ranges from 40 to 110~Myr and thus shorter than $\tau_{\rm sec}^{\rm min}$.

It is uncertain whether the Oort cloud distribution is completely or only partially reset after the AGB phase. If the relevant Oort-cloud phase-space distribution was already established before the WD phase, we can adopt $\dot{M}_Z^{\rm tot}$. Otherwise, $\dot{M}_Z^{\rm tot}$ should be interpreted as a steady-state maximum rate, with the instantaneous rate $\dot{M}_Z^f$ being a more realistic proxy. However, in the latter case, the expected and observed rates are even more closely aligned ($<1$~dex).

Regarding the three unpolluted WDs, they lie in the outer tail of the \(\rho_{\rm eff}\) profile, where the cluster tidal field approaches the Galactic-tide regime. Moreover, their secular timescales are relatively long, $\tau_{\rm sec}\sim500-700$\,Myr, comparable to the age of the cluster. This likely implies that the cluster tide has not had sufficient time to significantly perturb their exo-Oort clouds on secular timescales. Consequently, the total accretion rates for these WDs may be effectively limited to $\dot{M}_Z^f$, shown in Table \ref{tab:tidalfinalresults}, which for EGGR 29 and HG 7-85 are consistent with, or below, the upper limits inferred by Sahu et al. (in prep.). Furthermore, EGGR 29 may be the remnant of a blue straggler \citep{Pasquini2023}, whose binary-driven formation history could potentially explain the absence of detectable pollution if the mechanism proposed in this paper is the main driving cause.

However, assuming an identical exo-Oort cloud to that of the Solar System for every WD introduces a high level of epistemic uncertainty. Indeed, Oort clouds are expected to be a by-product of star formation in dense stellar environments \citep{Torres2026a}, but the formation efficiency of an Oort cloud can be reduced or truncated for several reasons: a lack of giant planets in wide orbits to increase the orbital energy of planetesimals towards large enough semi-major axes \citep{Dones2004}; the presence of massive, close-in giant planets that eject planetesimals out of the system \citep{Wyatt2017}; or the early migration of the former \citep{Portegies2021}. These factors can all suppress Oort cloud formation, resulting in an unconstrained star-to-star spread  beyond the reported statistical uncertainties.

LAWD 18 and LAWD 19 illustrate this directly: they share essentially the same tidal environment ($R\approx 1.4$ and $1.9$~pc; and $\rho_{\rm eff} \approx 0.5$~M$_{\odot}$~pc$^{-3}$) with their $\dot{M}_Z^{\rm tot}$ values within one standard deviation; yet differ by a factor of $\sim 60$ in observed accretion rates. Therefore, our accretion rates should be read as the expected rates for a WD that retained a Solar-like Oort cloud, with an equally expected observed scatter set by cloud-to-cloud variations.

{Moreover, the cluster tide acts along a preferred axis (the normal to the WD orbit), steadily removes the comets that feed the loss cone and, near the cluster centre (LAWD 18 and LAWD 19), adds a comparable apsidal precession (Appendix~\ref{app:isotropic}). It could therefore make cluster exo-Oort clouds anisotropic, or even far from spherical, whereas Eqs.~\eqref{eq:emptylosscone} and \eqref{eq:filledlosscone} assume isotropy. Our rates, including the instantaneous ones, therefore apply to an isotropic cloud and should be regarded as upper limits once the cluster tide has had time to reshape it; quantifying this effect will require N-body simulations in a live cluster potential.}

\citet{Farihi2013} showed that the Si/C ratios of LAWD 18 and HZ 7 are more consistent with rocky material than with volatile-rich, icy bodies. At first sight, this might appear difficult to reconcile with an exo-Oort cloud origin; however, several considerations suggest that the two are not necessarily incompatible.

First, the Solar Oort cloud itself is not expected to consist exclusively of icy bodies. Simulations and observations predict that between $4\%$ and $12\%$ of its population may consist of rocky, ice-free objects \citep{Shannon2015, Vida2023, Kuksenko2025}. Second, because the progenitor stars of these WDs were relatively massive and luminous, volatile depletion may have extended to larger distances in their protoplanetary discs, potentially favouring the formation of a more refractory exo-Oort-cloud population. Third, the accretion of volatile-rich bodies need not preserve their bulk composition in the material ultimately observed in the WD atmosphere: volatiles can sublimate and accrete first, followed later by the refractory component \citep{Brouwers2023}. Consequently, a WD observed after the volatile-rich phase has subsided could display an apparently rocky composition even if the original accreted body contained a substantial volatile fraction. Fourth, km-sized objects must remain parked  beyond $\sim16$, $\sim 30$ and $\sim 130$~au (for iron, rocky and water-ice compositions, respectively) to survive around young, hot ($T_{\rm eff} \gtrsim 20,000$~K) WDs, favouring pollutants originating in exo-Kuiper belts and beyond \citep{Veras2026}.

We emphasise that the comparison with the rates inferred from stellar flybys in the cluster should be regarded as an order-of-magnitude estimate: our perturber census provides only a lower limit, being restricted to the $\sim 15\,000$ stars with 6D kinematics within 50~pc of the cluster centre (Sect.~\ref{subsec:field_sample}). Furthermore, the impulsive approximation is well suited to assessing whether an encounter can significantly perturb comets at large $a$, but it becomes less reliable in the adiabatic regime. This is because, in principle, an adiabatic flyby could still change $L$ by varying $e$ and $I$, potentially pushing a comet toward the loss cone, even if $a$ remains constant. Therefore, a robust assessment of the relative importance of cluster tides and stellar flybys will ultimately require detailed $N$-body integrations of exo-Oort clouds embedded in a live cluster potential. 

With the exception of LP 475-242 and HZ 14, the remaining WDs show $\dot{M}_Z^{\ast}$ above the UV detection threshold of $\sim 10^5$~g~s$^{-1}$. Among them,  LAWD 18 and LAWD 19 exhibit the largest $\dot{M}_Z^{\ast}$ values. This is particularly relevant since \citet{Rickman2008} demonstrated that the combined action of Galactic tides and stellar flybys can produce accretion rates significantly larger than the sum of their individual contributions. If a similar synergy occurs in open clusters, as there is no obvious reason to expect otherwise, then the resulting total accretion rates for these WDs could be even higher than predicted here.

In all, we want to emphasise that the external mechanism presented here can easily coexist with others, as they are not mutually exclusive. In fact, dynamical triggers acting on internal planetesimal reservoirs have been shown to produce accretion rates as high as $10^9$~g~s$^{-1}$ assuming the existence of a $1~M_\oplus$ asteroid belt \citep{Mustill2018}, with more typical rates in the range $10^7-10^8$~g~s$^{-1}$ \citep{Williams2024}. These values are typically an order of magnitude higher than those produced by the cluster tide in the Hyades. 
In addition, recent work has shown that close-in planetary companions can suppress the delivery of material to the WD atmosphere by dynamically scattering inward moving bodies  \citep{OConnor2023, Pham2024}. Recent simulations show that over $80\%$ of the small bodies in eccentric orbits can be cleared out by $\sim 0.5$~$M_{\rm J}$ planets \citep{Zhang2026}. Note, however, that with the accretion rates derived here, even if the presence of a planet reduces the pollution rate by one order of magnitude, the resulting reduced rates ($\dot{M}_Z^{\rm tot}\approx 10^5$~g~s$^{-1}$) would still be at the detection threshold. 

Establishing which mechanism dominates in clusters, external versus internal, would require an unbiased comparison with polluted WDs in the field. This, in turn, requires a larger sample of WDs in open clusters with UV spectroscopic coverage. While the census of WDs in open clusters is growing fast \citep[e.g.][]{Miller2026}, access to high-resolution UV spectroscopy remains limited. Such observations are particularly important for the young, hot WDs typically found in open clusters, since optical spectral signatures such as Ca II H\&K become undetectable for $T_{\rm eff} > 15000$~K \citep{Koester2014}, implying that some WDs currently classified as unpolluted may, in fact, be false negatives. A systematic UV survey of cluster WDs therefore provides a direct observational test of the role of cluster tides in driving WD pollution. 

\section{Conclusions}\label{sec:conclusions}

The Hyades provides a useful benchmark for assessing the role of cluster tides in WD pollution. We find that despite its relatively low density and advanced dynamical evolution, the cluster tidal field remains strong enough to drive exo-Oort-cloud comets toward the WD disruption radius at rates consistent with the observed pollution. This finding indicates that cluster tides may remain effective even in relatively loose and dynamically evolved systems, broadening the range of open cluster environments in which this mechanism may operate. Because the model depends only on the cluster density profile and on the WD mass and cluster-centric position, it can be readily extended to other WDs and stellar clusters.

Stellar flybys have also been tested as a complementary driver of comet injection, using $\textit{Gaia}$ data to reconstruct the close encounters undergone by each WD in the Hyades during the last 1~Myr. The inferred comet injection and mass accretion rates are typically about an order of magnitude lower than those produced by the cluster tide, suggesting that the smooth cluster tidal field dominates over individual stellar encounters in the Hyades. 

More generally, our framework provides a simple way to estimate cluster-tide-driven accretion rates for WDs in other open clusters using their astrometry, masses, and the cluster density profile. The improved astrometric precision, RVs, and completeness expected from the recently released \textit{Gaia} DR4, together with increasingly well-constrained cluster density profiles, should considerably expand the number of systems to which this approach can be applied. The ultimate validation of the results, however, will require dedicated FUV spectroscopic surveys of WDs in open clusters. Our methodology provides a physically motivated way to identify and prioritise the most promising targets for such campaigns. 

\begin{acknowledgements}

We thank the anonymous referee for their constructive comments, which improved this manuscript. In particular, we thank the referee for suggesting the analysis on the apsidal precession. The authors wish to thank Snehalata Sahu and Boris Gänsicke for sharing the UV Si abundances of the Hyades WDs used for comparison with our results.
XPC acknowledges financial support from the Spanish National Programme for the Promotion of Talent and its Employability grant PRE2022-104959 cofunded by the European Social Fund. EV and JLGM acknowledge support from the \textit{DISCOBOLO} project funded by the Spanish Ministerio de Ciencia, Innovaci\'on y Universidades under grant PID2021-127289NB-I00. EV also acknowledges support from the Agencia Estatal de Investigación (AEI) through the Severo Ochoa Centre of Excellence accreditation awarded to the Instituto de Astrofísica de Canarias, grant CEX2025-001609-S, funded by MICIU/AEI/10.13039/501100011033. AJM acknowledges support from the Swedish Research Council (Project grant 2022-04043) and the Swedish National Space Agency (Career grant 2023-00146). XPC and MM acknowledge support from the Spanish Ministerio de Ciencia, Innovaci\`on y Universidades under grant PID2024-157964OB-C22; from the Xunta de Galicia and the European Union (FEDER Galicia 2021-2027 Program) Ref. ED431B 2024/21, ED431B 2024/02, and CITIC ED431G 2023/01. This work has made use of data from the European Space Agency (ESA) Gaia mission and processed by the Gaia Data Processing and Analysis Consortium (DPAC). Funding for the DPAC has been provided by national institutions, in particular, the institutions participating in the Gaia Multilateral Agreement.

\end{acknowledgements}

%

\bibliography{aa}

\appendix
\nolinenumbers

\section{Mathematical derivations}

\subsection{Orbit-averaged tidal tensor}\label{sc:appendix1}
Here we show how Eq.~\eqref{eq:averagedtensor} follows from Eq.~\eqref{eq:sphericaltensor}. Since the potential $\Phi(R)$ is spherical, its value is conserved over one WD orbit and $\Phi(R) = \langle\Phi(R)\rangle$. Then, to prove Eq.~\eqref{eq:averagedtensor} we only need to compute $\langle\hat{\mathbf{n}}\hat{\mathbf{n}}^{\rm T}\rangle$. Since the WD orbit around the cluster centre is planar, we assume without loss of generality that this plane is XY, and hence $\hat{\mathbf{n}} = (\cos{\nu t}, \sin{\nu t}, 0)$, with $\nu$ being the orbital angular frequency. Therefore,
\begin{equation}
    \hat{\mathbf{n}}\hat{\mathbf{n}}^{\rm T}=
    \begin{pmatrix}
    \cos^2{\nu t}    &   \cos{\nu t}\sin{\nu t}    &   0   \\
    \cos{\nu t}\sin{\nu t}    &   \sin^2{\nu t}    &   0   \\
    0   &   0   &   0
    \end{pmatrix}
\end{equation}
and using that $\langle\cos^2{\nu t}\rangle$ = $\langle\sin^2{\nu t}\rangle = \frac{1}{2}$ and $\langle\cos{\nu t}\sin{\nu t}\rangle = 0$, it follows that $\langle\hat{\mathbf{n}}\hat{\mathbf{n}}^{\rm T}\rangle = \frac{1}{2}(\mathbf{I}- \hat{\mathbf{z}}\hat{\mathbf{z}}^{\rm T})$ with $\hat{\mathbf{z}}$ being the vector normal to the orbital plane. Subsequently, we only need to replace the last equality in Eq.~\eqref{eq:sphericaltensor} to obtain Eq.~\eqref{eq:averagedtensor}.

\subsection{Double-averaged secular Hamiltonian}\label{sc:appendix2}

Here we derive Eq.~\eqref{eq:hamiltoniancampbell} by averaging Eq.~\eqref{eq:tidalpotential} over the Keplerian orbit of the comet. Let Eq.~\eqref{eq:tidalpotential} be the potential of the cluster tide. We can average it along the Keplerian orbit of the comet (with orbital period $P$), by means of $\langle\Phi_{\rm CT}\rangle = \frac{1}{P}\int_{0}^{P}\Phi_{\rm CT}\, dt = \frac{1}{2\pi}\int_{0}^{2\pi}\Phi_{\rm CT}\,d\mathcal{M}$, where $\mathcal{M}$ is the mean anomaly. However, since the $T_{rr}$ and $T_{\theta \theta}$ terms do not depend on the cometary orbit, we have
\begin{equation}\label{eq:potavgappendix}
    \langle \Phi_{\rm CT}\rangle = 
    \frac{1}{4}\left(T_{\theta\theta}+ T_{rr}\right)
    \underbrace{\langle r^2\rangle}_{A} 
    + \frac{1}{4}\left(T_{\theta\theta} - T_{rr}\right)
    \underbrace{\langle\left(\mathbf{r}\cdot \hat{\mathbf{z}}\right)^2\rangle}_{B}.
\end{equation}
The terms $A$ and $B$ can be straightforwardly integrated taking into account that $r=a(1-e\cos{E})$, $\mathbf{r}\cdot\hat{\mathbf{z}} = r\sin{(f+\omega)\sin{I}}$, and $d\mathcal{M} = (1-e\cos{E})dE$; so that
\begin{equation}
\begin{aligned}
    A:\langle r^2\rangle &= \frac{1}{2\pi}\int_{0}^{2\pi}a^2(1-e\cos{E})^2\,d\mathcal{M} \\ &= \frac{a^2}{2\pi}\int_{0}^{2\pi}(1-e\cos{E})^3\,dE = a^2\left(1+\frac{3e^2}{2}\right){\rm ,\,and}
\end{aligned}
\end{equation}
\begin{equation}
\begin{aligned}
    B:\langle \left(\mathbf{r}\cdot \hat{\mathbf{z}}\right)^2\rangle &= \frac{1}{2\pi}\int_{0}^{2\pi}r^2\sin^2{(f+\omega)}\sin^2{I}\,d\mathcal{M} \\ &= \frac{\sin^2{I}}{2\pi}\int_{0}^{2\pi}r^2\sin^2{(f+\omega)}(1-e\cos{E})\, dE\\&=\frac{a^2}{2}\sin^2{I}\left[(1-e^2) + 5e^2\sin^2{\omega}\right].
\end{aligned}
\end{equation}
For the last equality we used that $\omega$ is constant, $\sin^2{(f+\omega)} = \frac{1}{2}(1-\cos{2f}\cos{2\omega}+ \sin{2f}\sin{2\omega})$, $\langle r^2\cos{2f}\rangle = \frac{5}{2}a^2e^2$, $\langle r^2\sin{2f}\rangle = 0$, and $A$. Hence, after substituting back $A$ and $B$ in Eq.~\eqref{eq:potavgappendix}, Eq.~\eqref{eq:hamiltoniancampbell} follows.

\subsection{When can the isotropic apsidal precession be neglected?}
\label{app:isotropic}

As discussed in Sect.~\ref{sec:analytic_model}, the first term of Eq.~\eqref{eq:hamiltoniancampbell} exerts no torque, but it adds an apsidal precession to that driven by the second term, $\hat{\mathcal{H}}_\omega$. From $\dot{\omega}=\partial\hat{\mathcal{H}}/\partial L$, we can split $\dot{\omega}=\dot{\omega}_{\rm iso}+\dot{\omega}_{\rm ani}$, with
\begin{equation}
    \dot{\omega}_{\rm iso} = -\frac{3}{4}\sqrt{\frac{a^3}{GM_{\rm WD}}}\left(1-e^2\right)^{1/2}\left(T_{rr}+T_{\theta\theta}\right)
\end{equation}
and
\begin{equation}
    \dot{\omega}_{\rm ani} = \frac{C}{2}\sqrt{\frac{a^3}{GM_{\rm WD}}}\,\frac{\left(1-e^2\right)+5\sin^2\omega\left(e^2-\sin^2 I\right)}{\left(1-e^2\right)^{1/2}},
\end{equation}
which are the isotropic and anisotropic apsidal precession rates, respectively. Their ratio is then
\begin{equation}\label{eq:apsidal_ratio}
    \frac{|\dot{\omega}_{\rm iso}|}{|\dot{\omega}_{\rm ani}|} = \frac{K\left(1-e^2\right)}{\left|\left(1-e^2\right)+5\left(e^2-\sin^2 I\right)\sin^2\omega\right|},
\end{equation}
with
\begin{equation}\label{eq:K_definition}
    K = \frac{3\,|T_{rr}+T_{\theta\theta}|}{2C} = \frac{|3\rho(R)-\bar{\rho}_{\rm enc}(R)|}{\bar{\rho}_{\rm enc}(R)-\rho(R)},
\end{equation}
where the last equality follows from Poisson's equation, $T_{rr}+2T_{\theta\theta}=4\pi G\rho$, and $T_{\theta\theta}=4\pi G\bar{\rho}_{\rm enc}/3$.

Two cases must be distinguished. If $I\neq\pi/2$, the ratio in Eq.~\eqref{eq:apsidal_ratio} vanishes as $e\to1$, and $\dot{\omega}_{\rm iso}$ becomes negligible as comets approach the loss-cone boundary (except near $\omega=0$ or $\pi$, where the ratio equals $K$). If $I=\pi/2$, instead, Eq.~\eqref{eq:apsidal_ratio} simplifies to
\begin{equation}
    \frac{|\dot{\omega}_{\rm iso}|}{|\dot{\omega}_{\rm ani}|} = \frac{K}{|1-5\sin^2\omega|},
\end{equation}
which is independent of the eccentricity. This second case is the relevant one for comet injection: since $L_z$ is conserved, only comets with $|L_z|<L_{\rm crit}$ can enter the loss cone, and these remain close to $I=\pi/2$ during most of their secular cycle. For these comets, the relative importance of the isotropic precession therefore depends on $K$ alone (that is, on the density profile and the WD location): apart from the vicinity of $\sin^2\omega=1/5$, where $\dot{\omega}_{\rm ani}$ changes sign and the ratio diverges, it lies between $K/4$ (at $\omega=\pi/2$) and $K$ (at $\omega=0$).

The isotropic precession is therefore a minor correction for near-polar comets ($I\approx\pi/2$) whenever $K\ll1$, but it becomes comparable to the anisotropic one when $K\gtrsim1$, and can then disrupt the coherence of the eccentricity excitation. From Eq.~\eqref{eq:K_definition} and since $\rho>0$, the condition $K\geq1$ is equivalent to $\rho(R)\geq\bar{\rho}_{\rm enc}(R)/2$, which holds only in the inner, core-like region of the cluster. In our sample, this condition is met only by the two WDs closest to the cluster centre, LAWD~18 and LAWD~19 (Table~\ref{tab:K}). For the remaining five WDs, $K\leq0.5$, so $\dot{\omega}_{\rm iso}$ is at most half of $\dot{\omega}_{\rm ani}$. 

\begin{table}[h]
\footnotesize
\caption{Relative importance of $\dot{\omega}_{\rm iso}$.}
\label{tab:K}
\centering
\begin{tabular}{lcc}

\hline\hline
Name & $\rho/\bar{\rho}_{\rm enc}$ & $K$ \\
\hline
LAWD 18    & 0.67 & 3.1  \\
LAWD 19    & 0.57 & 1.7  \\
LP 475-242 & 0.43 & 0.50 \\
HZ 7       & 0.42 & 0.43 \\
EGGR 29    & 0.30 & 0.14 \\
HZ 14      & 0.27 & 0.25 \\
HG 7-85    & 0.25 & 0.34 \\
\hline
\end{tabular}
\end{table}

Finally, since the isotropic term does not contribute to $\dot{L}$, it does not affect the instantaneous rates ($\Gamma_{\rm f}$ and $\dot{M}_{Z}^{\rm f}$), which only require the loss cone to be refilled every orbit. Only the secular rates, which rely on the slow drift of comets towards the loss-cone boundary, can be reduced where $K\gtrsim1$; those of LAWD~18 and LAWD~19 should therefore be regarded as upper limits.

\onecolumn 
\section{List of close stellar encounters}\label{sc:list_encounters}

Table~\ref{tab:encounters} lists the individual close encounters between
the Hyades WDs and passing stars identified in this work. For each
encounter, we give the spectral type and mass of the perturber, together
with the encounter parameters: the time ($t_{\rm enc}$, negative for past
encounters), the minimum distance ($d_{\rm min}$), the relative velocity
($v_{\rm rel}$), and the critical semi-major axis ($a_{\rm crit}^{\ast}$) used to infer the flyby-induced accretion rates in Sect.~\ref{sec:gaia_based_flybys}.

\begin{table*}[ht]
\centering
\caption{Close stellar encounters with the Hyades WDs.}
\label{tab:encounters}
\begin{tabular}{llccccccc}
\hline\hline
Name & \textit{Gaia} DR3 source ID & SpT & $M_\star$ & $t_{\rm enc}$ & $d_{\rm min}$ & $v_{\rm rel}$ & $a_{\rm crit}^{\ast}$ \\
   &                             &     & ($M_\odot$) & (Myr) & (pc) & (km\,s$^{-1}$) & ($10^4$\,au) \\
\hline
LAWD 18 & 47715063730746880 & M3.6 & $0.210 \pm 0.003$ & $-0.6^{+0.5}_{-1.8}$ & $1.73^{+0.19}_{-0.52}$ & $1.3^{+1.1}_{-0.7}$ & $4.5^{+1.2}_{-1.3}$ \\
 & 3404724758562462080 & G0 & $1.051 \pm 0.010$ & $-0.180^{+0.004}_{-0.005}$ & $0.764^{+0.077}_{-0.017}$ & $52.3^{+1.2}_{-1.3}$ & $4.72^{+0.42}_{-0.12}$ \\
 & 3313978112552491136 & A2Vs & $1.812 \pm 0.018$ & $-0.1^{+1.1}_{-0.4}$ & $1.0^{+0.3}_{-0.3}$ & $1.4^{+1.3}_{-0.7}$ & $1.5^{+0.4}_{-0.3}$ \\
 & 3312281669189449472 & K0 & $0.804 \pm 0.003$ & $-0.13^{+0.25}_{-0.19}$ & $1.079^{+0.035}_{-0.019}$ & $1.3^{+1.1}_{-0.6}$ & $1.96^{+0.08}_{-0.06}$ \\
 & 3312837025641272320 & F5V & $1.333 \pm 0.008$ & $-0.08^{+0.20}_{-0.59}$ & $1.42^{+0.10}_{-0.37}$ & $1.9^{+1.2}_{-0.5}$ & $2.16^{+0.14}_{-0.53}$ \\
 & 3313541056680391296 & M2 & $0.303 \pm 0.004$ & $-0.20^{+0.12}_{-0.26}$ & $0.42^{+0.13}_{-0.03}$ & $3.0^{+2.6}_{-2.0}$ & $1.37^{+0.28}_{-0.13}$ \\
\midrule
LAWD 19 & 3314393590508675456 & M5V & $0.1903 \pm 0.0018$ & $-0.49^{+0.09}_{-0.14}$ & $1.16^{+0.05}_{-0.04}$ & $6.2^{+1.4}_{-1.4}$ & $5.8^{+0.5}_{-0.6}$ \\
 & 152668843080781184 & G5V & $0.943 \pm 0.006$ & $-0.390^{+0.014}_{-0.015}$ & $1.31^{+0.16}_{-0.06}$ & $29.1^{+1.1}_{-1.0}$ & $6.4^{+0.6}_{-0.3}$ \\
 & 6583272171336048640 & M1V & $0.565 \pm 0.002$ & $-0.465^{+0.006}_{-0.007}$ & $0.51^{+0.11}_{-0.10}$ & $105.2^{+1.4}_{-1.5}$ & $6.0^{+1.3}_{-1.2}$ \\
 & 3314063977537054208 & A2IV-Vs & $1.92 \pm 0.04$ & $-0.2^{+0.3}_{-0.3}$ & $1.04^{+0.05}_{-0.13}$ & $3.3^{+1.4}_{-1.4}$ & $1.51^{+0.08}_{-0.18}$ \\
 & 3312025001943976064 & \ldots & $0.218 \pm 0.002$ & $-0.4^{+1.2}_{-0.3}$ & $1.74^{+0.29}_{-0.13}$ & $3.0^{+2.8}_{-2.0}$ & $5.9^{+1.6}_{-1.2}$ \\
\midrule
LP 475-242 & 3308501926171656832 & \ldots & $0.2195 \pm 0.0020$ & $-0.20^{+0.97}_{-0.15}$ & $1.74^{+0.07}_{-0.16}$ & $2.2^{+2.2}_{-1.4}$ & $5.0^{+1.8}_{-0.8}$ \\
 & 3309420014084185600 & \ldots & $0.190 \pm 0.005$ & $-0.04^{+0.02}_{-0.03}$ & $1.454^{+0.011}_{-0.007}$ & $8^{+3}_{-3}$ & $8.1^{+1.6}_{-2.1}$ \\
 & 3308470968047333248 & \ldots & $0.158 \pm 0.007$ & $-0.41^{+0.17}_{-0.50}$ & $0.99^{+0.18}_{-0.29}$ & $7^{+5}_{-4}$ & $6^{+3}_{-3}$ \\
\midrule
HZ 7 & 3305512074880681984 & G5 & $0.827 \pm 0.002$ & $-0.49^{+0.02}_{-0.03}$ & $0.46^{+0.20}_{-0.08}$ & $25.0^{+1.3}_{-1.4}$ & $2.2^{+0.8}_{-0.3}$ \\
 & 3305871825637254912 & F7V & $1.276 \pm 0.011$ & $-0.8^{+0.5}_{-1.3}$ & $1.4^{+0.3}_{-0.5}$ & $1.4^{+1.2}_{-0.7}$ & $2.1^{+0.5}_{-0.6}$ \\
 & 48548527903788288 & K2 & $0.835 \pm 0.003$ & $-0.192^{+0.005}_{-0.006}$ & $0.92^{+0.12}_{-0.12}$ & $52.2^{+1.2}_{-1.3}$ & $6.3^{+0.9}_{-0.9}$ \\
 & 3295883999449691264 & M1 & $0.458 \pm 0.003$ & $-0.5^{+0.3}_{-1.5}$ & $1.53^{+0.09}_{-0.54}$ & $1.4^{+1.1}_{-0.7}$ & $3.1^{+0.5}_{-0.9}$ \\
\midrule
EGGR 29 & 39496867148963840 & M3 & $0.368 \pm 0.002$ & $-0.254^{+0.017}_{-0.018}$ & $0.7^{+0.3}_{-0.4}$ & $25.3^{+1.7}_{-1.4}$ & $6^{+3}_{-3}$ \\
 & 47345009348203392 & G8V & $0.951 \pm 0.011$ & $-0.8^{+0.3}_{-0.7}$ & $1.74^{+0.08}_{-0.11}$ & $4.1^{+2.1}_{-2.0}$ & $3.5^{+0.8}_{-0.6}$ \\
 & 45367056650753280 & G0V & $1.092 \pm 0.008$ & $-0.8^{+0.3}_{-0.9}$ & $1.15^{+0.08}_{-0.18}$ & $3.3^{+2.1}_{-1.9}$ & $2.1^{+0.5}_{-0.4}$ \\
 & 3301771025223950336 & F8 & $1.263 \pm 0.011$ & $-0.201^{+0.004}_{-0.003}$ & $1.9^{+0.4}_{-0.4}$ & $39.0^{+1.0}_{-0.9}$ & $9.4^{+2.1}_{-2.0}$ \\
 & 46975436002187136 & F6V & $1.359 \pm 0.009$ & $-0.8^{+0.3}_{-0.4}$ & $1.7^{+0.8}_{-0.3}$ & $3.4^{+2.1}_{-1.7}$ & $2.89^{+0.75}_{-0.09}$ \\
 & 3312136499294830848 & F5V & $1.411 \pm 0.017$ & $-0.7^{+0.2}_{-0.6}$ & $1.47^{+0.15}_{-0.30}$ & $4.4^{+2.2}_{-2.0}$ & $2.6^{+0.7}_{-0.7}$ \\
 & 47803952373768960 & M2 & $0.366 \pm 0.004$ & $-0.6^{+0.3}_{-1.1}$ & $1.65^{+0.16}_{-0.42}$ & $3.1^{+2.1}_{-1.9}$ & $4.9^{+1.3}_{-1.9}$ \\
 & 3312348872541805184 & M3.5e & $0.351 \pm 0.003$ & $-0.6^{+0.3}_{-0.7}$ & $1.1^{+0.3}_{-0.3}$ & $4^{+2}_{-2}$ & $3.7^{+1.8}_{-1.6}$ \\
\midrule
HZ 14 & 5062172841616745856 & G1V & $0.998 \pm 0.010$ & $-0.616^{+0.014}_{-0.014}$ & $1.16^{+0.26}_{-0.09}$ & $63.5^{+1.4}_{-1.4}$ & $8.2^{+1.7}_{-0.6}$ \\
 & 291701396922348672 & G0 & $1.002 \pm 0.010$ & $-0.79^{+0.02}_{-0.02}$ & $1.33^{+0.43}_{-0.13}$ & $43.9^{+1.2}_{-1.2}$ & $7.7^{+2.5}_{-0.7}$ \\
 & 3305512074880681984 & G5 & $0.827 \pm 0.002$ & $-0.65^{+0.04}_{-0.05}$ & $0.60^{+0.17}_{-0.05}$ & $22.6^{+1.6}_{-1.6}$ & $2.7^{+0.8}_{-0.2}$ \\
 & 3263936658312134272 & K4 & $0.791 \pm 0.003$ & $-0.355^{+0.009}_{-0.008}$ & $0.4^{+0.3}_{-0.2}$ & $64.3^{+1.5}_{-1.5}$ & $2.9^{+2.2}_{-1.7}$ \\
 & 48548527903788288 & K2 & $0.835 \pm 0.003$ & $-0.253^{+0.008}_{-0.008}$ & $1.32^{+0.21}_{-0.20}$ & $50.0^{+1.5}_{-1.5}$ & $8.9^{+1.6}_{-1.5}$ \\
 & 3305847670741196544 & \ldots & $0.362 \pm 0.003$ & $-0.010^{+0.003}_{-0.003}$ & $1.27^{+0.07}_{-0.07}$ & $44.6^{+1.6}_{-1.4}$ & $12.4^{+0.7}_{-0.7}$ \\
 & 3306443434245315200 & \ldots & $0.202 \pm 0.002$ & $-0.5^{+0.7}_{-0.8}$ & $1.0^{+0.8}_{-0.4}$ & $3^{+4}_{-2}$ & $4.3^{+1.7}_{-2.3}$ \\
\midrule
HG 7-85 & 39925023848663040 & K8 & $0.752 \pm 0.002$ & $-0.1056^{+0.0019}_{-0.0021}$ & $1.548^{+0.006}_{-0.006}$ & $79.9^{+1.3}_{-1.3}$ & $14.58^{+0.13}_{-0.15}$ \\
 & 291701396922348672 & G0 & $1.002 \pm 0.010$ & $-0.534^{+0.011}_{-0.010}$ & $0.8^{+0.5}_{-0.3}$ & $45.1^{+0.9}_{-0.8}$ & $4.6^{+2.9}_{-1.9}$ \\
 & 3404724758562462080 & G0 & $1.050 \pm 0.010$ & $-0.274^{+0.005}_{-0.005}$ & $0.57^{+0.15}_{-0.05}$ & $53.0^{+1.0}_{-0.9}$ & $3.7^{+1.0}_{-0.3}$ \\
 & 65371399407749760 & \ldots & $0.817 \pm 0.002$ & $-0.49^{+0.03}_{-0.03}$ & $0.66^{+0.19}_{-0.06}$ & $16.3^{+1.1}_{-1.1}$ & $2.7^{+0.7}_{-0.3}$ \\
 & 2786203082290674048 & F2V & $1.388 \pm 0.016$ & $-0.510^{+0.011}_{-0.012}$ & $1.2^{+0.4}_{-0.4}$ & $50.5^{+1.1}_{-1.1}$ & $7^{+2}_{-2}$ \\
 & 5068141437406413952 & \ldots & $0.712 \pm 0.002$ & $-0.522^{+0.005}_{-0.005}$ & $1.22^{+0.27}_{-0.08}$ & $66.5^{+0.6}_{-0.6}$ & $10.8^{+2.3}_{-0.7}$ \\
 & 2493069773336748928 & K3/4V & $0.757 \pm 0.004$ & $-0.419^{+0.008}_{-0.008}$ & $0.28^{+0.24}_{-0.13}$ & $59.5^{+1.2}_{-1.2}$ & $2.2^{+1.9}_{-1.1}$ \\
 & 65371399405314304 & \ldots & $0.60 \pm 0.03$ & $-0.57^{+0.05}_{-0.05}$ & $0.62^{+0.26}_{-0.10}$ & $14.1^{+1.2}_{-1.1}$ & $2.8^{+1.2}_{-0.4}$ \\
\hline
\end{tabular}
\tablefoot{Central values are the medians of the Monte Carlo realisations; the superscripts and
subscripts give the 84th and 16th percentiles expressed as offsets from the
median. Negative values of $t_{\rm enc}$ indicate encounters that occurred in the past.}
\end{table*}

\end{document}